# Automated characterization of diffraction peaks in multi-detector energy dispersive micro-beam X-ray fluorescence spectra

**Michael W. M. Jones.[a,b] Scott J. VanBommel.[c] Brianna Ganly.[d] Harrison Taylor.[e] Mike M. Tice.[f] Xiaodong (Tony) Wang.[b] Chris M. Heirwegh.[g] Christoph E. Schrank.[h] David T. Flannery.[h] Joel A. Hurowitz.[i]**

[a] School of Chemistry and Physics, Queensland University of Technology, Brisbane, QLD, Australia

[b] Central Analytical Research Facility, Queensland University of Technology, Brisbane, QLD, Australia

[c] McDonnell Center for the Space Sciences, Washinton University, St. Louis, MO, USA

[d] Mineral Resources, Commonwealth Scientific and Industrial Research Organisation, Waite Campus, SA, Australia

[e] School of Physics and Astronomy, Monash University, Clayton, Vic, Australia

[f] Department of Geology and Geophysics, Texas A&M University, College Station, TX, USA

[g] Jet Propulsion Laboratory, California Institute of Technology, Pasadena, CA, USA

[h] School of Earth and Atmospheric Science, Queensland University of Technology, Brisbane, QLD, Australia

[i] Department of Geosciences, Stony Brook University, Stony Brook, NY 11794-2100

**Synopsis** Identifying and characterising diffraction in microbeam X-ray fluorescence mapping instruments opens the door to new and exciting science, particularly where other measurement techniques are unavailable such as extraterrestrial planetary exploration.

**Abstract** Mirco X-ray fluorescence (XRF) mapping instruments provide elemental maps of the sample. In addition to fluorescence, diffraction from crystalline regions of the sample is present in the spectra. While this diffraction can complicate elemental quantification, it is increasingly being recognised for its unique scientific value. Here, we present an algorithm for the automatic detection and characterisation of diffraction peaks in multi-detector micro-XRF spectra from polychromatic X-ray sources that is robust to noise and difference responses between the detectors. The algorithm correctly characterised over 85% of diffraction peaks in simulated data with no false peaks identified. We apply the algorithm to two datasets from the Planetary Instrument for X-ray Lithochemistry (PIXL) on the Mars 2020 *Perseverance* rover, highlighting the potential scientific value of the method.

## 1. Introduction

Focused micro-beam X-ray Fluorescence (XRF) mapping instruments, once dominated by synchrotron beamlines, are now commonplace in laboratory environments. In addition to providing detailed elemental maps, the diffraction detected by these instruments is increasingly recognised for its scientific value (Schmidt et al., 2025; Tosca et al., 2025; Williford et al., 2026). At synchrotron sources, diffraction occurs at the constant incident energy when monochromatic X-rays are used. Diffraction from monochromatic synchrotron XRF has been successfully extracted and used to provide additional information about the sample (Kirkwood et al., 2018; Schrank et al., 2024). In contrast, laboratory and fieldable instruments often use polychromatic X-ray tubes, exciting diffraction on a continuum of energy space comingled with XRF peaks, making their identification and characterisation more difficult (Nikonow & Rammlmair, 2016; Orenstein et al., 2023).

Diffraction can provide complimentary information to conventional XRF elemental abundance mapping such as identifying grain boundaries (Liu et al., 2022; Nikonow & Rammlmair, 2016; Orenstein et al., 2024; Tice et al., 2022), identifying minerals (Hansford, 2011; Jones et al., 2025; Kizovski et al., 2025), and elucidating crystallographic orientations (Jones et al., 2025). However, while some analyses can be achieved by clustering prominent peaks (Liu et al., 2022), more detailed analyses such as discriminating between elementally similar minerals requires accurate peak position and intensities (Hurowitz et al., 2025; Jones et al., 2025; Kizovski et al., 2025). Accurately characterising diffraction peaks in XRF mapping data is central to enabling these analytical studies where XRF alone does not provide sufficient information (Hurowitz et al., 2025; Jones et al., 2025; Kizovski et al., 2025).

Diffraction can be most readily identified in XRF spectra as peaks that either a) do not align with known XRF emission lines (Nikonow & Rammlmair, 2016), or b) occur in only one detector in a multi-detector instrument such as PIXL (Nikonow & Rammlmair, 2016, 2026; Orenstein et al., 2023; Sadeg et al., 2024). Diffraction in XRF spectra can negatively impact quantification by obfuscating signals and producing an additional and inconsistent background upon which fluorescence peaks are assessed (Nikonow & Rammlmair, 2016, 2026; Sadeg et al., 2024; Tanaka et al., 2017; VanBommel et al., 2025). Various methods have been developed to remove the effects of diffraction from the XRF data to improve the quantification accuracy, for example by comparing the spectra in each detector (Nikonow & Rammlmair, 2016, 2026; Orenstein et al., 2023; Sadeg et al., 2024; Schmidt et al., 2025).

Recently, an anomaly detection (AD) algorithm was developed to detect diffraction peaks in micro-XRF spectra (Wright et al., 2023). This method uses a t-test to determine the likelihood that a deviation between two spectra over a 200 eV window is due to noise or an anomaly such as anisotropic diffraction. If an anomaly is detected, the method returns the absolute value of the t-statistic as the effect size, the central energy of the 200 eV window, and the peak intensity of the difference between the two detectors at this energy (Wright et al., 2023). The diffraction peak location and intensity provided by the AD method has been successfully used in many cases (Liu et al., 2022; Orenstein et al., 2026; Orenstein et al., 2024; Tice et al., 2022). However, where accurate peak characterisation is required, manual diffraction peak identification and fitting has been the preferred approach (Hurowitz et al., 2025; Jones et al., 2025; Kizovski et al., 2025), which presents a different set of issues such as repeatability and user error, especially for large datasets. An automated method to characterise diffraction peaks in micro-XRF spectra would open possibilities for diffraction to be used to more widely to support XRF mineral identification (Hurowitz et al., 2025), grain measurements (Orenstein et al., 2026), and crystal orientations (Jones et al., 2025), which are of particular interest for extraterrestrial instruments where limited analytical methods are present.

Here, we present a method of automated diffraction peak characterisation that identifies diffraction where the filtered difference between two detectors exceeds a noise threshold, considering different detector responses, and returns the Gaussian peak fit parameters for each identified diffraction peak. We use simulated data to develop and test the method and then apply it to data from the Planetary Instrument for X-ray Lithochemistry (PIXL) (Allwood et al., 2020) on the Mars 2020 Perseverance rover. PIXL is a two detector (detector A and B) micro-beam XRF mapping instrument mounted to the arm of the rover (Allwood et al., 2020) that maps elemental distributions in both natural surfaces and abraded rock surfaces that have been cleared of loose regolith and dust (Moeller et al., 2020). Two PIXL scans are considered here: The first scan on the Dourbes abrasion patch, on a highly crystalline igneous outcrop in the Séítah formation on the Jezero crater floor measured on Martian day (sol) 257 of the Mars 2020 mission (Liu et al., 2022; Tice et al., 2022; Treiman et al., 2025), and the second of two scans on the Berry Hollow abrasion patch, a fine-grained siliciclastic rock with a fine Ca-sulfate filled fracture in the Shenandoah formation at the front of the Jezero sedimentary fan measured on sol 507 (Jones et al., 2025; Stack et al., 2024).

## 2. Method

A Monte Carlo simulation true to the PIXL geometry was performed using the EGSnrc photon transport code (Kawrakow, 2001) to model PIXL spectra without diffraction using the *Dourbes* bulk chemical composition drawn from Liu et al. (Liu et al., 2022). The simulation modelled the positioning of the X-ray tube, detectors, and sample with no surface topography. The radiation source was modelled as the primary tube spectrum, calculated for an optic in place as described in Heirwegh et al. (Heirwegh et al., 2022). Secondary and higher interactions of the fluorescent photons are automatically modelled in the simulation. The simulated spectra were convoluted with a detector response with a peak width taken from analysis of the PIXL data of the *Dourbes* abrasion patch (Appendix A) and Poisson noise added as the variance of the number of counts per channel (Müller, 1972), with an example result shown in Figure 1a. Taking the difference between the two spectra without diffraction results in a profile that has contributions from the addition of Poisson noise to each individual spectrum, together with the impacts of different detector responses (Fig. 1b, orange dashed line).

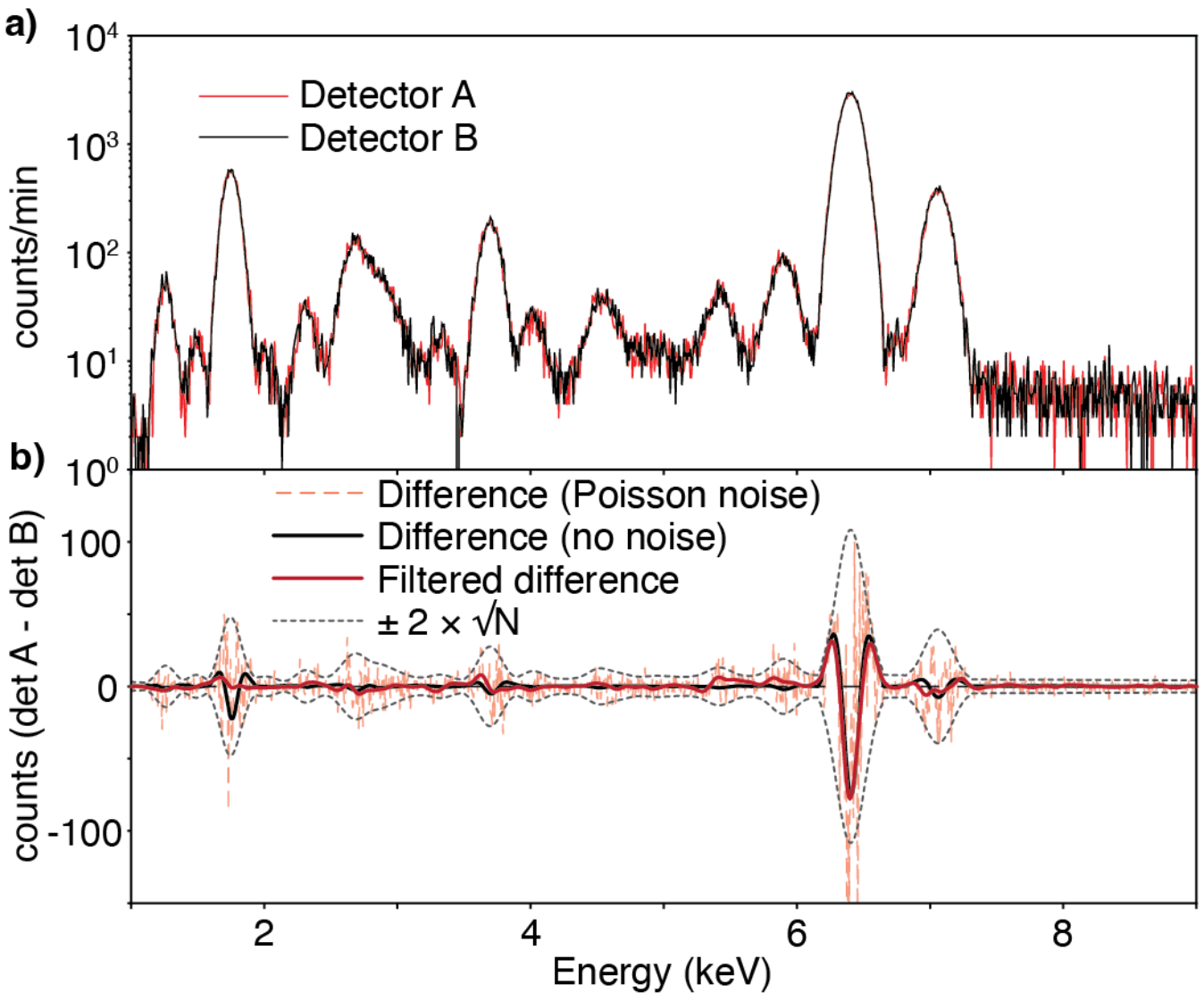

**Figure 1** Examples of simulated PIXL spectra (a) and the difference between each spectrum, showing the impact of noise and the impact of different detector responses (b).

When no noise is present, the difference between the two detectors clearly shows several residual peaks resulting from the different peak widths (Fig. 1b; solid black line), most notably around the largest fluorescence peaks (Si at ~1.7 keV and Fe at ~6.4 keV). The widths of the peaks are not the same for each detector and are not constant throughout the scan, predominantly due temperature variations (VanBommel et al., 2019)(Appendix A). As a result, the intensity and location of these residual peaks are hard to predict, and the peaks can be mistaken for diffraction peaks.

The extent of Poisson noise in the difference spectrum varies with the counts in each channel. We define the extent of the expected Poisson noise as a noise threshold, $T$:

$$T = 2\sqrt{N} \tag{1}$$

where $N$ is the simulated counts per channel before noise and diffraction is added. The black dotted line in Fig. 1b indicates this expected limit of Poisson noise in the difference spectrum. For experimental data, $N$ is taken as the average of the counts per channel over multiple points. However, since the per-channel counts in each spectrum depend on the sample composition, the noise threshold for each component is not fixed. To ensure that an accurate noise threshold is used, the major elemental data are first grouped using k-means clustering with a minimum of 50 points in each cluster to ensure sufficient statistics and that diffraction signals do not dominate the noise threshold.

Peaks that are less than this noise threshold cannot be reliably identified as diffraction as they could be the result of additive Poisson noise in the difference spectrum. To reduce the impacts of Poisson noise on the identification of potential diffraction peaks, a matched filter (Turin, 1960) can be applied to the difference spectra, here modelled as a Gaussian with a fixed width of 100 eV. Inspection of Fig. 1b shows that the filtered difference spectrum (solid red line) maintains spectral features while reducing the impacts of noise in the raw difference spectrum. Where fluorescence peaks in both detectors are free from diffraction, they are fitted with Gaussian functions and the fitted peaks in each detector subtracted from each other (Appendix B). This creates a spectrum that reflects the contributions from the different peak widths in each detector. This can be subtracted from the filtered difference spectrum to create a width-corrected filtered difference spectrum. In the ideal case, a diffraction peak can be identified as a peak where the width-corrected filtered difference spectrum has a greater magnitude than the noise threshold. However, the presence of noise, low signal-to-noise peaks, and sample inhomogeneities can impact the different detector responses. Therefore, to reduce the chance residual peaks due to different detector responses being classified as diffraction, we limit diffraction identification to where to magnitude of both the width-corrected filtered difference spectrum and the filtered difference spectrum exceed the noise threshold.

Surface topography can have an impact on the intensity of the signal that reaches each detector (Schmidt et al., 2025). Before the difference spectrum can be calculated, the intensities of the two detectors need to be normalised relative to each other, considering any diffraction that may be present. While the simulations presented here did not include surface topography, the experimental data has variations due to surface topography (Schmidt et al., 2025). In this work, the diffraction-free per-channel intensity of the signal in detector B was adjusted to be equal to that of detector A by fitting a line to the difference between the intensity of the characteristic fluorescence peaks that are free from diffraction, as described in Appendix B, and then multiplying the detector B spectrum by this line.

The process to detect diffraction peaks in XRF spectra (Fig 2a) is summarised as follows:

1. Characteristic fluorescent peaks are fitted to each spectrum from both detectors. The difference between the diffraction-free fitted fluorescent peaks is calculated and referred to as the width-difference spectrum (Fig 2b, Appendix B).
2. The difference between the spectra from the two detectors is calculated and referred to as the difference spectrum (Fig 2c).
3. The noise threshold is calculated for each chemically distinct region of the scan (eq. 1).
4. A matched filter is applied to the difference spectrum to reduce the impact of noise of peak detection. This is referred to as the filtered difference spectrum (Fig 2d).
5. The width-difference spectrum is subtracted from the filtered difference spectrum. This is referred to as the width-corrected filtered difference spectrum (Fig 2e).
6. Channels where the magnitude of both the filtered difference spectrum and the width-corrected filtered difference spectrum are greater than the noise threshold are identified. The peak positions (identified as the points where the first derivative of the width-corrected filtered difference spectrum is equal to zero) within these selected channels are then used as the initial guess of potential diffraction peak locations (Fig 2f, black arrows).
7. Gaussian peaks are fitted to the unfiltered difference spectrum, corrected for peak width effects using the initial guess of the potential diffraction peak locations, bounded to within $\pm$ 6 detector channels (~47 eV) and the calculated energy-dependent peak width (Fig 2g).

8. The fitted Gaussian peaks are then subtracted from the difference spectrum, and step 7 is repeated to allow for fitting of pairs of adjacent peaks.

9. The fitted peak energy, amplitude, and width of each peak is recorded, together with the calculated fit errors (Fig 2h).

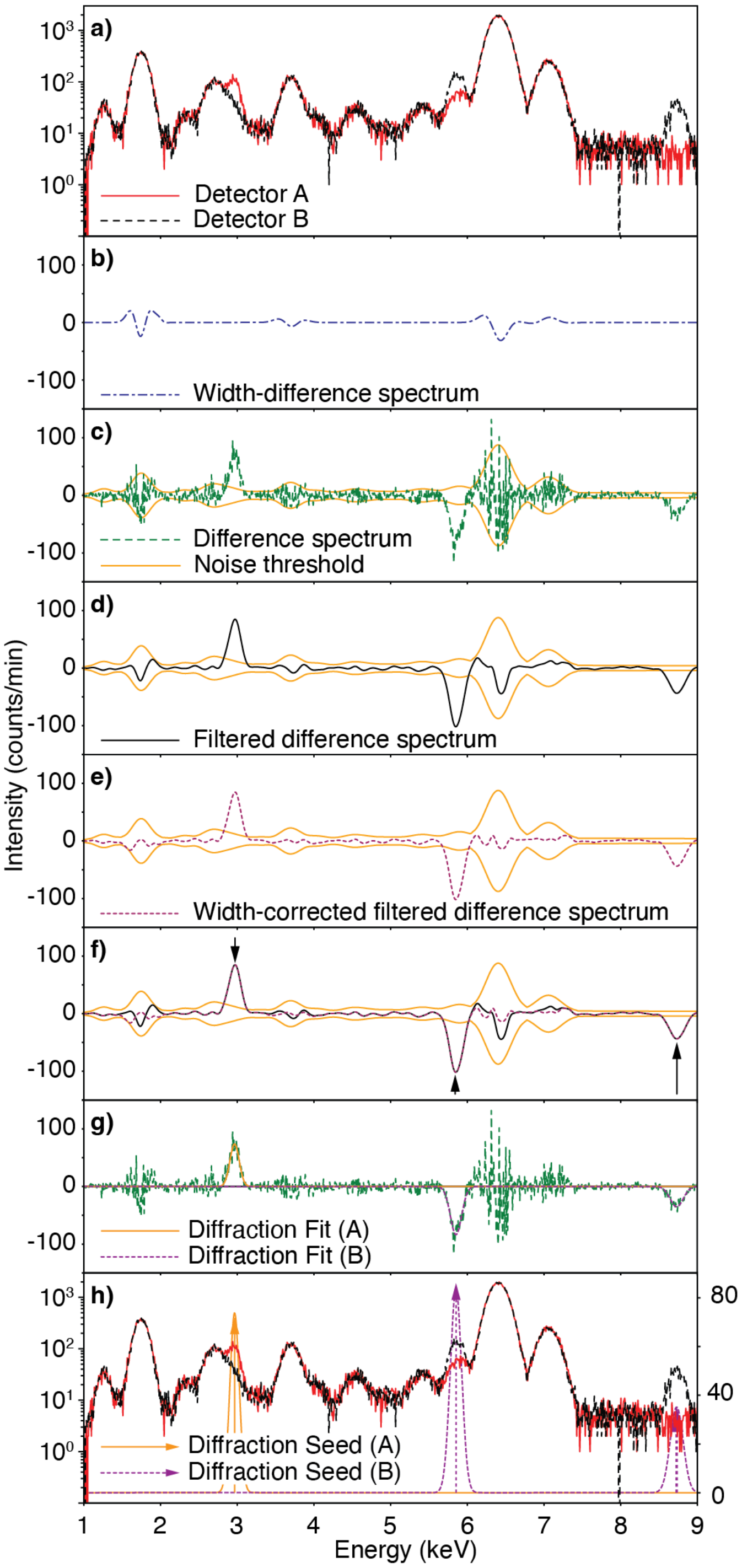

**Figure 2** Simulated spectra a) with three added diffraction peaks. The process to detect diffraction peaks in XRF spectra (b-g; see text for details). The diffraction seeds in h) are the locations and intensities of the diffraction peaks added to the simulated spectra in a). The location and intensity of the diffraction peaks found match with the seeds to within ±1 eV and ±2 counts/min of the seeded energies and intensities. Line styles remain consistent throughout the panels.

## 3. Results

Simulations of 1000 integration points with between 2 to 12 diffraction peaks, randomly drawn from the simulated diffraction distribution (Appendix C), were processed using the above method. The simulated peak energies and intensities, together with the fitted peak energies, intensities, and widths along with the errors associated with each fit were recorded (Fig 3, Table 1). 5107 diffraction peaks with intensity greater than the noise threshold were simulated. Of these, 4403 peaks were correctly identified within 0.5 times the energy-dependent full width at half maximum (FWHM) with a median energy difference of 5.2 eV. The fitted intensity of these diffraction peaks was within a median of 2.11 counts/min (4.3%) of the simulated diffraction peak intensity above the noise threshold. 704 simulated peaks were not found in 426 simulated integration points. Simulated peaks that were not found are largely due to either two peaks at similar energies and amplitude in both detectors or in the same detector at similar energies (Fig 3b). The last type of peak that failed to fit was where the simulated peak intensity was within a few counts of the noise threshold. No false peaks were identified.

Figure 3 shows two example simulations demonstrating the accuracy of the algorithm and some cases where the algorithm fails to detect diffraction peaks. Peaks separated by greater than approximately 1 $\times$ full width at half maximum (FWHM) are identified as two distinct peaks (Figure 3a, peaks 3A, 4A and peaks 7B, 8B). Peaks separated by less than approximately 1 $\times$ FWHM were identified as one peak (Figure 3b, peaks 9A, 10Ab), with the energy of resulting fitted peak approximating the intensity weighted mean energy of the two peaks. Peaks that occur equally (within the noise threshold) cannot be identified (Figure 3b, peaks 13A, 14B) as these violate the anisotropic diffraction assumption. This example highlights the difficulty in detecting isotropic diffraction, such as diffraction from a powder, using this method.

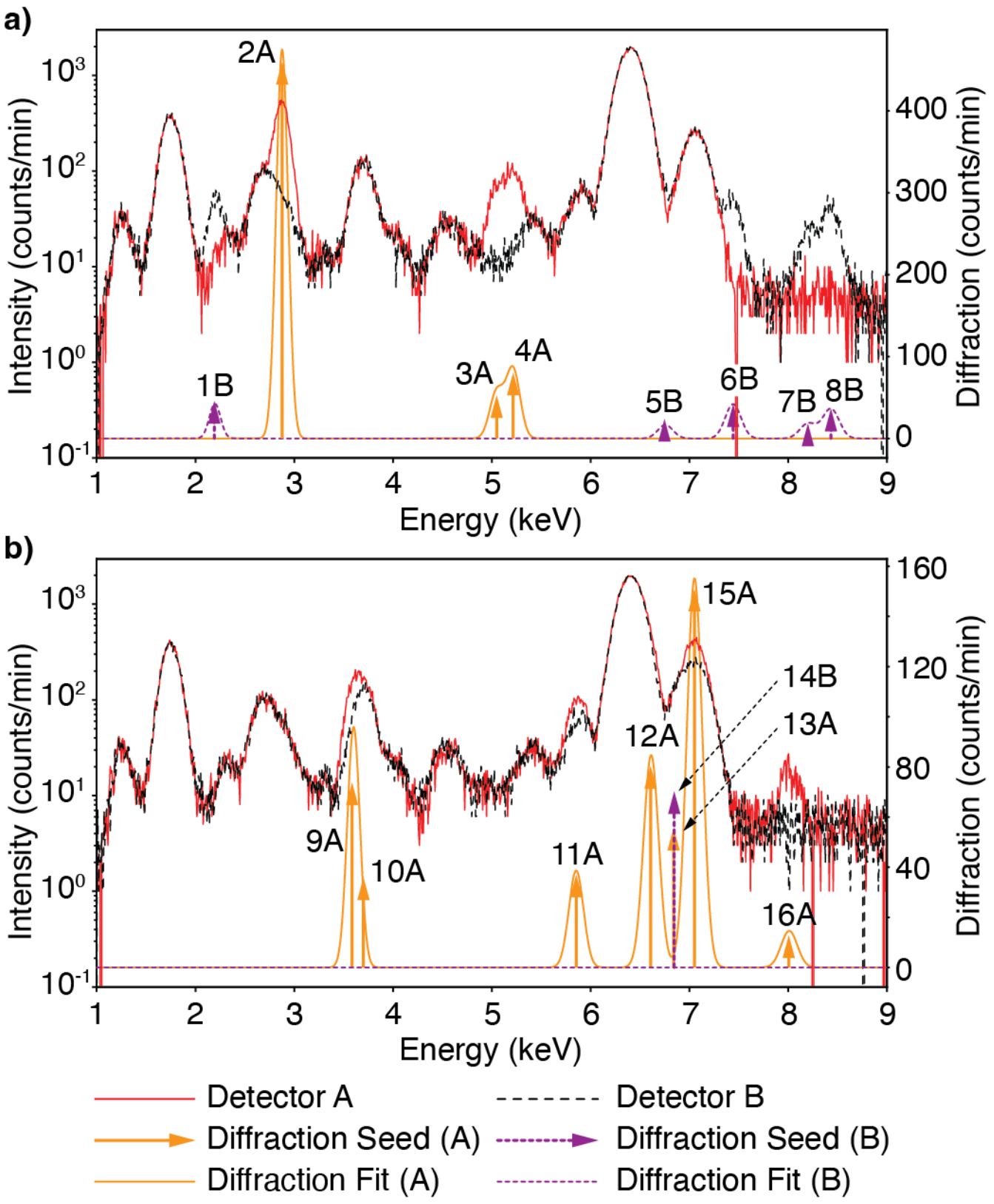

**Figure 3** Representative simulated diffraction fits. (a) shows a typical output where all seeded diffraction peaks are fitted at the correct energy and intensity. (b) shows a case where seeded diffraction peaks are missed due to two peaks in the same detector at a similar energy (peak 10A) and two peaks in different detectors at a similar energy (peaks 13A and 14B). The solid red and dashed black lines represent the spectra in each detector (log scale, left axis), solid orange and dashed purple arrows indicate the energy and position of the seeded diffraction in each detector (linear scale, right axis), and the solid orange and dashed purple lines represent the found diffraction peaks in each detector (linear scale, right axis)

**Table 1** Simulated (Seed) and fitted (Fit) diffraction for the two points presented in Figure 3. Peaks 1 – 8 refer to Fig. 3a, peaks 9 – 16 refer to Fig 3b.

| Peak | Seed Energy (keV) | Seed Intensity (counts/min) | Fit Energy (keV) | Fit Intensity (counts/min) | Fit FWHM (keV) |
| --- | --- | --- | --- | --- | --- |
| 1B | 2.191 | 46 | 2.197 ± 0.009 | 43 ± 5 | 0.135 ± 0.020 |
| 2A | 2.878 | 459 | 2.877 ± 0.001 | 475 ± 5 | 0.142 ± 0.002 |
| 3A | 5.049 | 52 | 5.048 ± 0.027 | 56 ± 10 | 0.166 ± 0.040 |
| 4A | 5.216 | 80 | 5.214 ± 0.018 | 85 ± 10 | 0.167 ± 0.018 |
| 5B | 6.747 | 24 | 6.756 ± 0.025 | 17 ± 5 | 0.182 ± 0.060 |
| 6B | 7.442 | 42 | 7.442 ± 0.010 | 42 ± 5 | 0.188 ± 0.024 |
| 7B | 8.199 | 18 | 8.200 ± 0.049 | 18 ± 5 | 0.195 ± 0.100 |
| 8B | 8.433 | 36 | 8.432 ± 0.025 | 36 ± 5 | 0.197 ± 0.051 |
| 9A | 3.586 | 74 | 3.601 ± 0.005 | 96 ± 6 | 0.151 ± 0.011 |
| 10A | 3.701 | 36 | NA | NA | NA |
| 11A | 5.855 | 37 | 5.854 ± 0.013 | 39 ± 6 | 0.174 ± 0.029 |
| 12A | 6.607 | 80 | 6.612 ± 0.006 | 85 ± 5 | 0.181 ± 0.014 |
| 13A | 6.840 | 56 | NA | NA | NA |
| 14B | 6.846 | 70 | NA | NA | NA |
| 15A | 7.051 | 151 | 7.052 ± 0.007 | 155 ± 7 | 0.185 ± 0.013 |
| 16A | 8.005 | 12 | 8.015 ± 0.034 | 14 ± 5 | 0.193 ± 0.081 |

NA = peak not detected

The routine was then applied to the *Dourbes* and *Berry Hollow 2* PIXL scans collected by the PIXL instrument on the Mars 2020 Perseverance rover. 15,483 fitted diffraction peaks were found in 3230 points in the *Dourbes* scan. In contrast, the previous AD approach (Wright et al., 2023) to detecting diffraction identified 10,203 diffraction peaks in 2946 points, missing many clear diffraction peaks (Fig 4a). 237 diffraction peaks in 220 points were found in the *Berry Hollow 2* scan, compared to 85 peaks in 81 points with the existing AD approach (Wright et al., 2023). The bulk of the diffraction is concentrated in a thin Ca-sulfate filled fracture, which contains crystalline gypsum and anhydrite (Jones et al., 2025). This feature contains 54 points, with 23 of them containing identified diffraction using the current approach, compared to 3 points using the previous approach. Figure 4b shows an example where a prominent peak in this Ca-sulfate feature was missed by the existing approach. This diffraction peak was previously identified manually and matched to the (022) anhydrite peak (Jones et al., 2025).

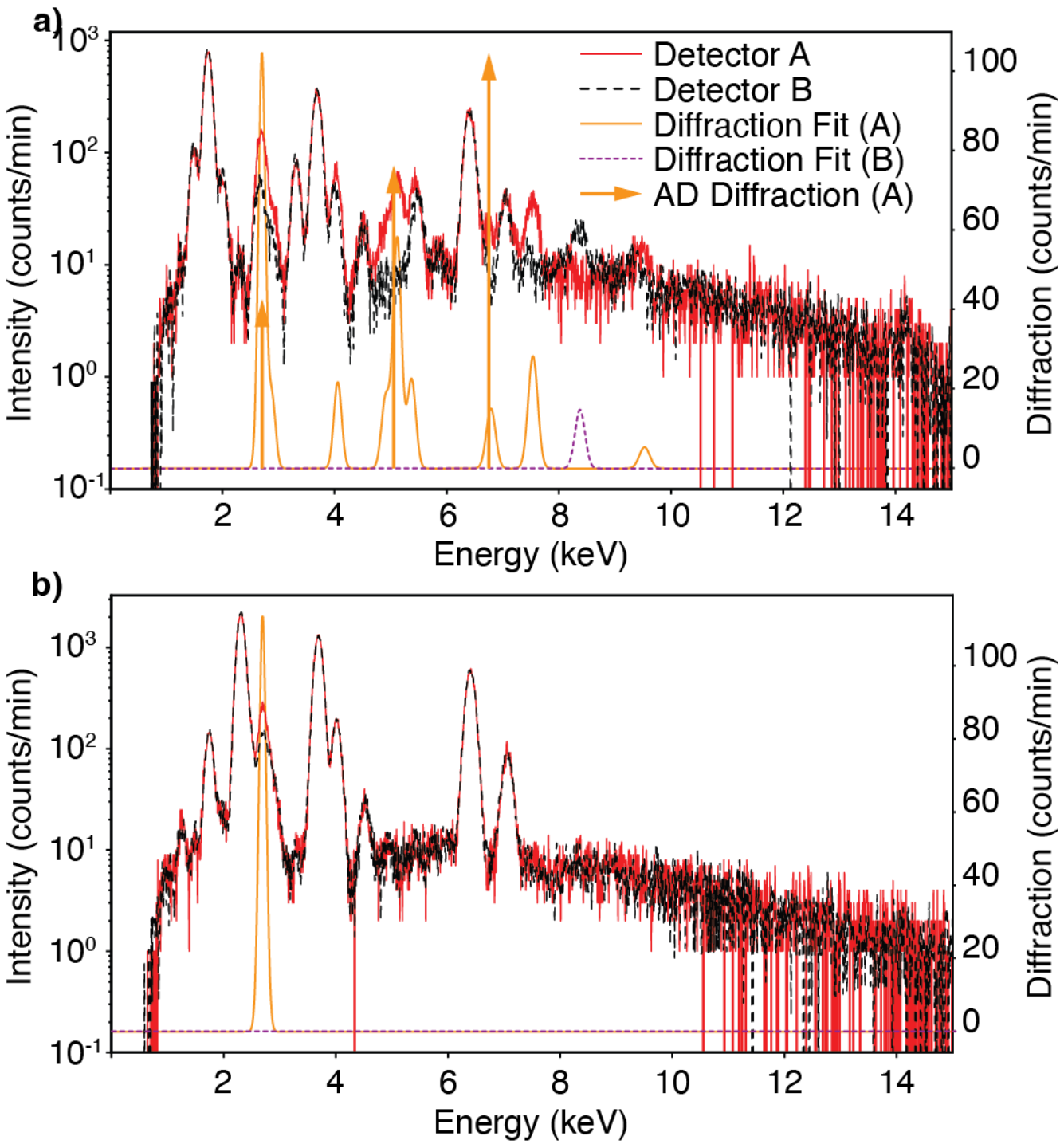

**Figure 4** Representative spectra from the *Dourbes* (a) and *Berry Hollow 2* (b) PIXL scans. The solid red and dashed black lines represent the spectra in each detector (log scale, left axis), solid orange arrows in (a) indicate the energy and intensity of the diffraction peaks identified using the existing anomaly detection (AD) algorithm in each detector (linear scale, right axis), and the solid orange and dashed purple lines represent the found diffraction peaks in each detector using the method described here (linear scale, right axis).

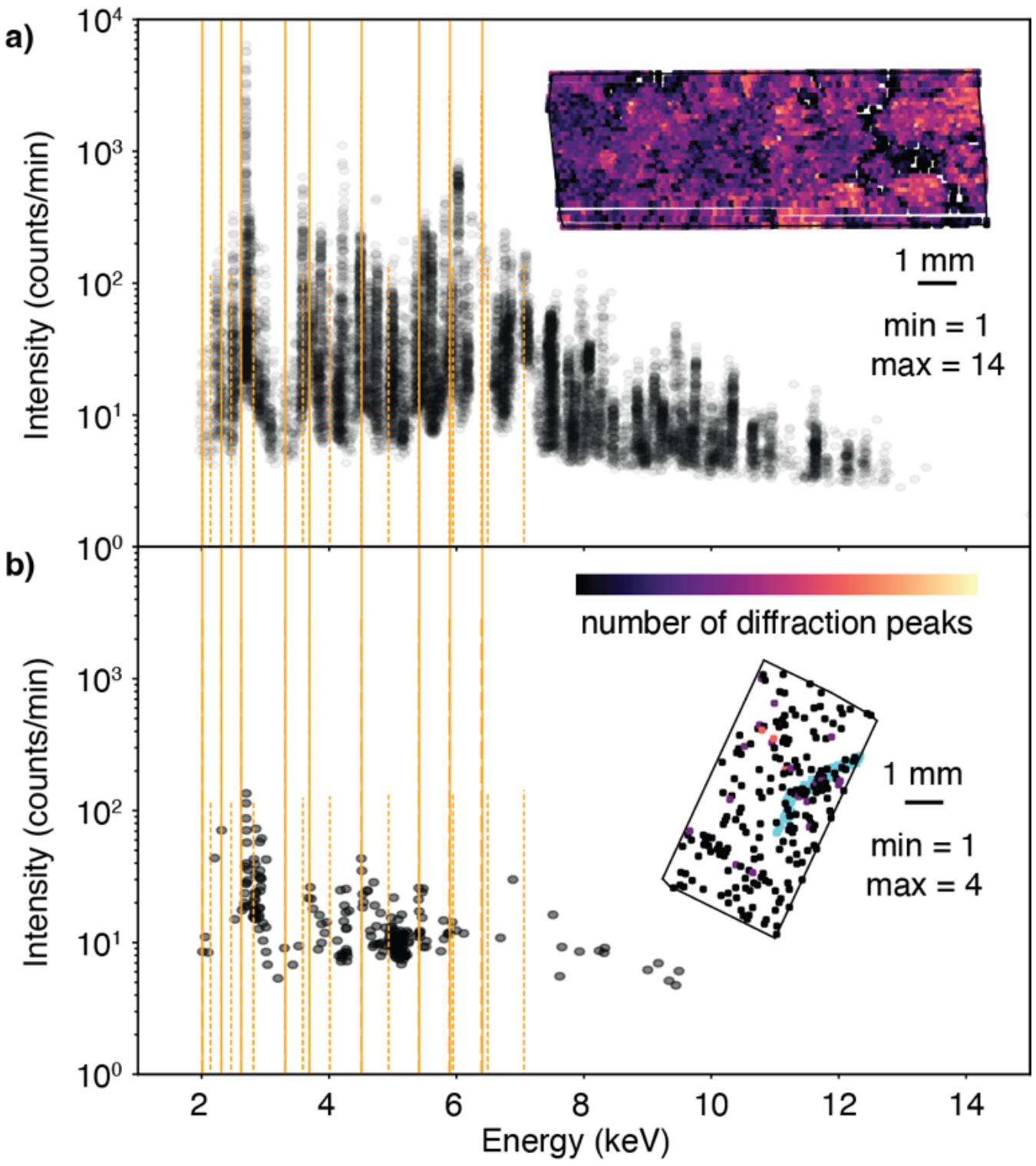

**Figure 5** Plot of the intensity as a function of energy for identified diffraction peaks for the *Dourbes* (a) and *Berry Hollow 2* (b) PIXL scans (each black circle represents one peak). Inspection of (a) reveals that the diffraction is not evenly distributed and instead loosely clustered at discrete energies. Overlaying the K$\alpha$ and K$\beta$ lines (solid and dashed vertical orange lines, respectively) reveals that the discrete diffraction energies are independent of the X-ray emission energies of major and minor elements. Maps of the number of diffraction peaks per integration for the *Dourbes* and *Berry Hollow 2* PIXL scans are shown in the insets of (a) and (b). The highly crystalline *Dourbes* scan shows similar features to those identified previously (Liu et al., 2022; Tice et al., 2022). The fine-grained *Berry Hollow 2* scan shows significantly fewer diffraction peaks as expected due to the prominence of smaller grains that fall below the limit of detection with PIXL (Tice et al., 2022). The cyan points in (b) represent the location of the Ca-sulfate rich points, which have a higher density of diffraction peaks (53%) than the surrounding fine-grained rock (15%).

Figure 5a shows discrete energy clustering of diffraction of the *Dourbes* dataset that is independent of the characteristic X-ray emission energies. This suggests that the distribution of the measured diffraction is related to the sample mineral content instead. To test this hypothesis, we investigate a region of the scan rich in olivine (Tice et al., 2022). A plot of the intensity as a function of energy for identified diffraction peaks in the olivine-rich regions is shown in Figure 6a (972 diffraction peaks in 161 integration points). The individual peaks were normalised to the incident spectrum intensity and grouped by taking the mean of the normalised diffraction intensity every 5.2 eV (the median error in the peak position in the simulated data). In energy-dispersive X-ray Diffraction (ED-XRD), different *hkl* diffractions corresponds to different photon energies. The combination of the beam convergence and detector solid angle allows a single *hkl* to diffract at a range of energy-angle combinations, with the range of allowable energies increasing as a function of energy (Orenstein et al., 2024). The ambiguity of the diffracted energy was included by convolving the grouped diffraction peaks with a Gaussian with an energy-dependent width, with the resulting profile shown in Figure 6b.

An ED-XRD spectrum was simulated with the TOPAS software (Scarlett et al., 2009), which calculates diffraction intensities based on the energy-depended atomic form factor and atomic arrangements in the olivine crystal structure (Heinemann et al., 2006). The resulting diffraction intensities are different to those recorded in ICDD PDF card, which is normally calculated or measured using a fixed energy equivalent to CuK$\alpha$ radiation at approximately 8.046 KeV. As the measured diffraction represents several large crystals, a strong preferred orientation is present that alters the relative intensity from the calculated ED-XRD pattern from powdered olivine. In addition, diffraction peaks with an intensity lower than the noise threshold (eq. 1), and diffraction peaks that occur equally in both detectors, cannot be identified using this method, further limiting the accuracy of the measured peak intensities. To attempt to compensate for this, an $8^{th}$ order spheric harmonics intensity correction was computed in multiple refinement runs. The resulting calculated profile is presented in Figure 6b together with the residual, which shows agreement particularly in the low-energy region (<4 keV), which is more important for phase identification due to less *hkl* overlap. The refined detector angle of $2\theta = 158.5° \pm 3.5°$ is in close agreement with the PIXL $2\theta$ of 158° (Tice et al., 2022). However, despite the limitations discussed here, this analysis supports the hypothesis that the discrete diffraction grouping observed in Figure 5a is a result of sample composition rather than a spectral artefact or instrument effect.

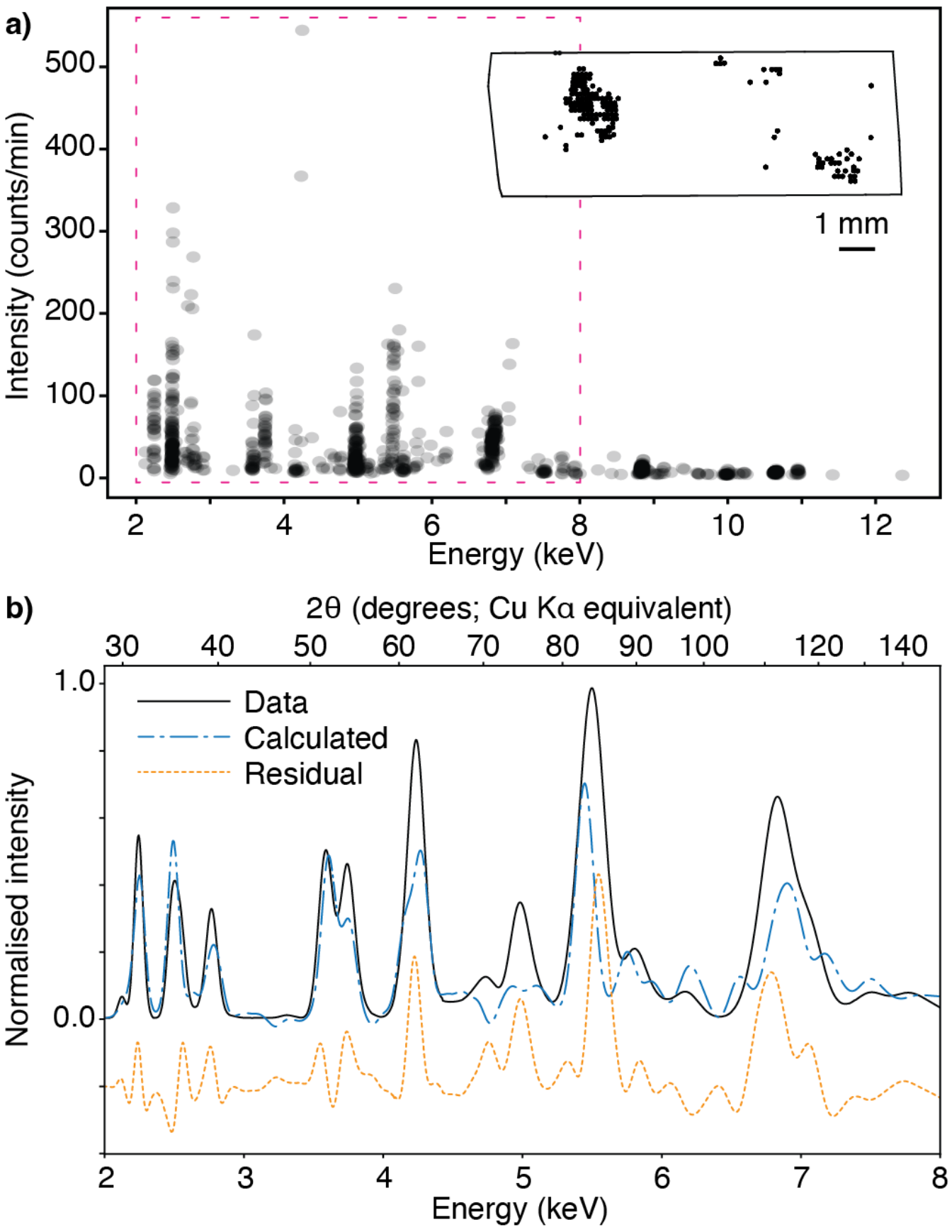

**Figure 6** (a) Subset of the diffraction data presented in Figure 5a from integration points that have previously been identified as olivine (Tice et al., 2022). (b) The olivine diffraction data presented as a 1D diffraction profile within the energy range 2 keV to 8 keV as shown with the dashed box in (a), normalised to the incident spectrum and convolved with an Gaussian with an energy-dependent width to represent the instrument broadening (Orenstein et al., 2024). The calculated profile for olivine (Heinemann et al., 2006) and the residual from the fit show good agreement for the low angle (< 4 keV; < 60°) peaks, indicating the measured diffraction is a result of the sample and not an artefact.

For consistency, the diffraction profile is presented as a function of energy. However, a second horizontal axis on the top of the plot with the equivalent Cu K$\alpha$ diffraction angle is presented.

## 4. Discussion and conclusion

We have presented an algorithm for the automated characterisation of energy-dependent diffraction in X-ray fluorescence spectra in the presence of noise and different detector responses. Simulations showed that peaks were characterised with a high degree of accuracy in both energy and intensity. The algorithm is robust to different detector responses, with no false peaks detected. Simulated diffraction peaks that could not be successfully fitted were largely due to either the proximity of two peaks in one detector or where diffraction is approximately equal in both detectors. Applying the algorithm to two scans from the PIXL instrument showed good agreement to the data, with accurate identification of peaks missed by the existing method but found using manual peak identification (Fig. 4).

Powder XRD measures many randomly orientated microcrystals to completely measure reciprocal space. Alternatively, single crystal XRD measures a single isolated crystal at many orientations. CheMin on the MSL *Curiosity* rover sonically oscillates fine grains to approximate a powder (Blake et al., 2012). Scanning PIXL over many randomly orientated grains that are sufficiently large to diffract anisotropically and thus be identifiable in the fluorescence spectra could potentially yield similar results. Figure 6 illustrates this potential route for PIXL. However, in practice this ability is likely to be limited by a) the lack of low-energy diffraction that translates to missing the low angle peaks, b) the energy-dependent noise threshold that obscures many low intensity peaks, and c) the inconsistent grain sizes with fixed orientations that result in peak intensities that do not match those obtained from powder or single-crystal XRD.

Information obtained from diffraction peaks in laboratory and fieldable micro-XRF mapping instruments has delivered scientific outcomes that were otherwise unobtainable (Hurowitz et al., 2025; Jones et al., 2025; Kizovski et al., 2025). The method presented here provides a robust diffraction characterisation and will allow for the improved application of current diffraction-enabled analyses (Jones et al., 2025; Orenstein et al., 2026) and potentially additional analytical methods to be developed. This method will find immediate application for existing and future PIXL data, with potential application to all fieldable and laboratory micro-XRF mapping instruments.

**Acknowledgements** We acknowledge the efforts of the Mars 2020 Perseverance Science and Engineering Teams. This effort was carried out, in part, at the Jet Propulsion Laboratory, California Institute of Technology, under a contract with the NASA (80NM0018D0004). Additional funding acknowledgements include Mars 2020 Phase E funding under contract with the NASA to the Jet Propulsion Laboratory: S.J.V. (1715776), and Mars 2020 Participating Scientist Program via NASA (S.J.V.–80NSSC21K0328).

**Conflicts of interest** The authors declare no conflict of interest

**Data availability** PIXL spectra are available online via NASA's Planetary Data System (https://pds-geosciences.wustl.edu/m2020/urn-nasa-pds-mars2020_pixl/data_processed/) as is PIXL's baseline spectrum analysis software, PIQUANT (https://zenodo.org/records/6959225). Software developed for this work is publicly available on GitHub (https://github.com/jonesmw/DiffractionFinder).

## Appendix A. Peak width analysis

Energy dispersive solid-state detectors have an energy-dependent full width at half maximum resolution, $FWHM(E)$, given by (Jenkins, 1999; Schlosser et al., 2010):

$$FWHM(E) = 2.35\sqrt{\varepsilon FE + ENC} \qquad \text{(A1)},$$

where $\varepsilon$ is the average energy required to make an electron hole pair, $F$ is the Fano factor, $E$ is the X-ray energy, and $ENC$ is the equivalent noise charge.

To determine the energy-dependent resolution of each of the PIXL detectors, fluorescent K$\alpha$ peaks for Si, Ca, Mn, Fe were fitted (Fig. 7a) to individual spectra following SNIP background subtraction (Ryan et al., 1988) from the *Dourbes* abrasion patch scan for detectors A and B (n = 3333 spectra × 2 detectors). The intensity-weighted mean and standard deviation for each fitted FWHM were fitted to equation A1 and reveal a consistent trend where the width of detector A is on average 2.4 eV FWHM wider than detector B. Analysis of the *Berry Hollow 2* scan (n = 1665 spectra × 2 detectors) reveals a similar trend albeit at a slightly greater width. Due to the different bulk composition, the fluorescent K$\alpha$ peaks for Si, S, Ca, Fe were used (Fig. 7b).

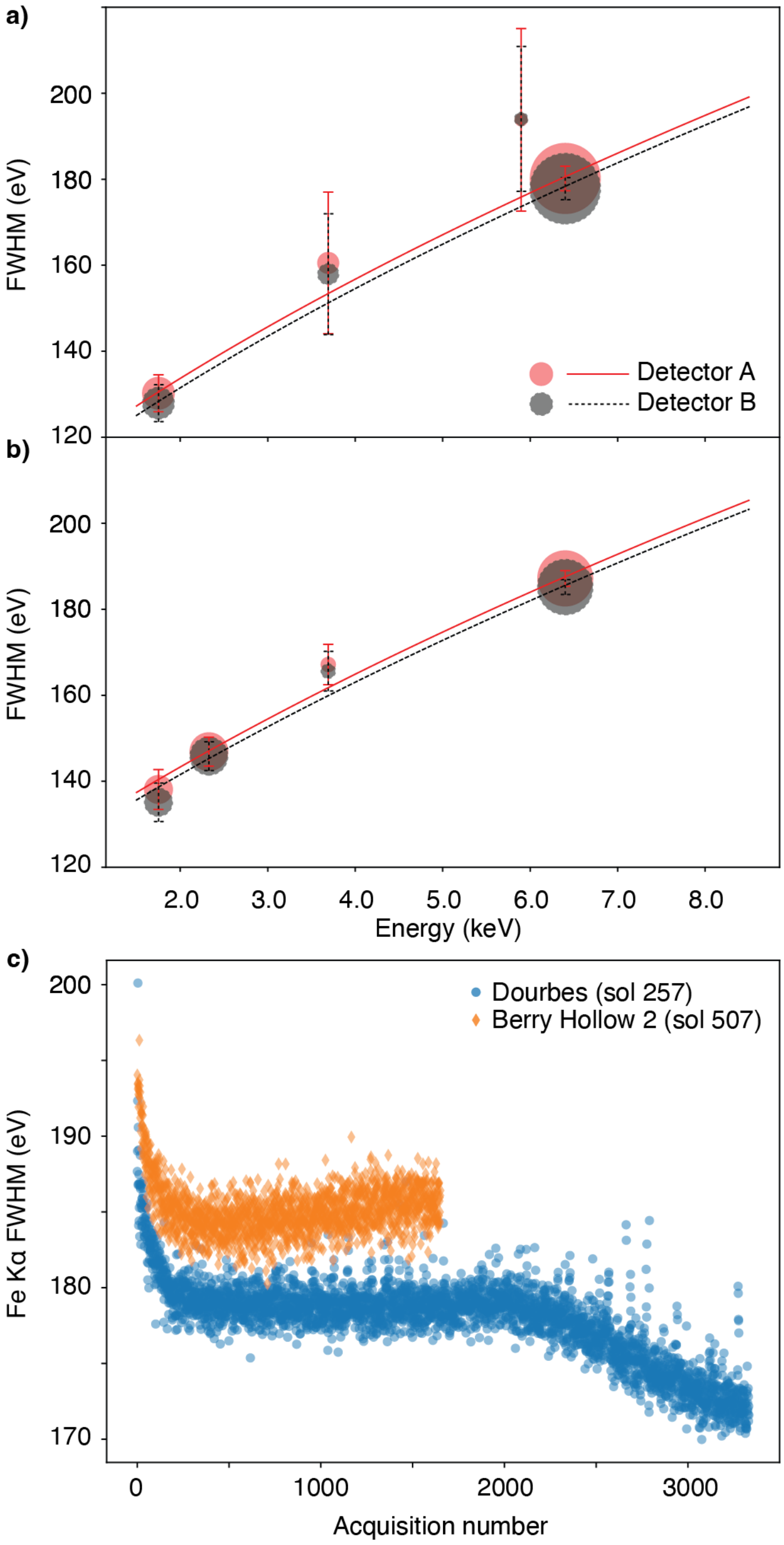

**Figure 7** Energy-dependent peak widths fitted to the *Dourbes* (a) and *Berry Hollow 2* (b) PIXL scans. The individual points represent the intensity-weighted mean and standard deviation of the fits to individual points, with the area of the marker proportional to the mean intensity of the peak. The solid lines represent the fit of these points to equation A1. Lower intensity peaks (such as Ca K$\alpha$ at ~3.7keV) show a higher variability likely due to lower signal-to-noise ratio. As the fit is weighted to the intensity for each peak, these low-intensity peaks contribute less to the fit. Variation of the fitted width of the Fe K$\alpha$ peak for both datasets as a function of acquisition number (c) shows the variation in the detector resolution during a single scan and over time, with the *Berry Hollow 2* scan occurring 250 sols after the *Dourbes* scan.

## Appendix B. Peak fitting and width difference modelling

Characteristic X-ray emission peaks were fitted as follows. For each characteristic X-ray emission peak, the expected energies ($E_i$) and relative intensities ($a_i$) of the emission lines were drawn from the Python module xryaydb (Newville et al., 2025). An amplitude factor ($A$) was applied to the set of emission lines, and each emission line set to the same Gaussian width ($\sigma$). For example, three emission lines make up the Fe K$\alpha$ peak; K$\alpha_1$, K$\alpha_2$, and K$\alpha_3$, with energies $E_1$, $E_2$, and $E_3$ of 6405.2 eV, 6392.1 eV, and 6267.4 eV and amplitudes of $a_1$, $a_2$, and $a_3$ of 0.5803, 0.2940, and 0.0003, respectively:

$$I(E) = A \sum_{i=1}^{n} a_i e^{-\left(\frac{(E-E_i)^2}{2\sigma^2}\right)} \tag{A2}$$

The full width at half maximum (FWHM) is related to the Gaussian width ($\sigma$) by:

$$FWHM = 2\sqrt{2ln(2)}\,\sigma \tag{A3}$$

For elements with $Z < 17$, the K$\alpha$ and K$\beta$ peaks are within the detector energy resolution and were therefore fitted as one set. The lines within each major peak are all set to the same width, which, together with the overall intensity, is a free parameter in the fit (Fig. 8a). The lines for each non-overlapping fluorescence peak identified in the bulk spectrum were fitted. Where two lines overlap, the $\alpha$ line was fitted (e.g., Mn K$\alpha$ was fitted over Cr K$\beta$). The response around the Rh L and Cl K lines was not fitted due to significant peak overlap resulting in non-unique solutions.

In the absence of sample inhomogeneities and diffraction, the area of the characteristic peaks should be the same in each detector, where area under each fitted peak $A$ was calculated as:

$$A = \sqrt{2\pi}\,\sigma I \tag{A4}$$

Diffraction that overlaps with a characteristic peak would result in a difference in the peak area (if the diffraction was coincident with an emission line) or a change in the peak shape (if the diffraction is coincident with the boarder peak but not at the exact emission energy). In the presence of noise, characteristic emission peaks in each of the two detectors are considered equal and free from diffraction effects when the relative difference between each peak area is less than 5%, and when the two peak areas are within the standard error of the fit. Where diffraction is coincident with a characteristic peak with an intensity greater than the Poisson noise, these conditions will not hold. Peaks, where the error in the fitted area exceeds the value for the fitted area, are not considered because the signal is below the noise. Peaks that are free from diffraction are summed within each detector (Fig 8b,c) and then these sums are subtracted from each other (Fig 8d). The result is an estimate of the residual peaks due to the different detector responses.

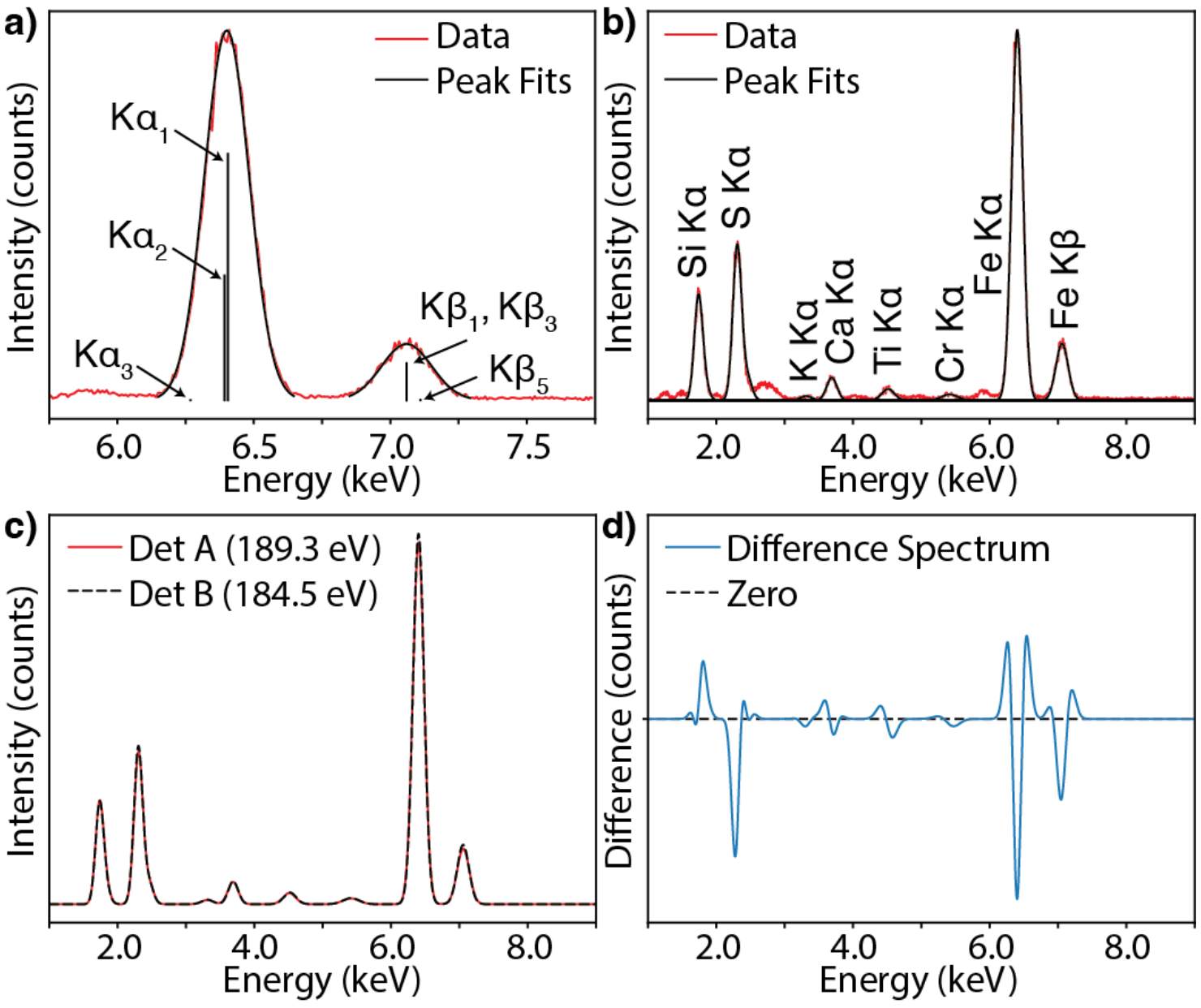

**Figure 8** Fe K peaks fitted to data from detector A, point 88 from the *Berry Hollow 2* scan. The position and intensities of the emission lines are shown (a). The sum of all emission peaks that meet the criteria described above for detector A (b) and for both detectors (c). The difference spectrum (c) shows how the difference between the two detector responses manifests when the difference between the two sets of peak fits is calculated.

## Appendix C. Diffraction distribution and simulation

Diffraction peaks, identified manually (Jones et al., 2025) from 100 randomly selected points from the Dourbes PIXL scan, reveal several trends (Fig 9). Firstly, the diffraction peak intensity largely scales with the incident spectrum intensity (dotted black line). Secondly, diffraction is less likely to be observed where the fluorescence peaks are the most intense (e.g., at the Fe $K\alpha$ and $K\beta$ peaks at ~6.4 and ~7.1 keV). These two observations explain why no diffraction peaks are identified below ~2 keV, and why few diffraction peaks are identified above ~13 keV. The exception is the region around the Rh L lines (~2.7 keV), where the incident spectra intensity is greatest (Jones et al, 2025).

The manually identified diffraction peaks provide a measure of the diffraction intensity. Diffraction amplitudes with an intensity greater than 5 counts/min were drawn from the region between $3.5\text{keV} \leq E \leq 6.0\text{keV}$ where the diffraction identification is not influenced by the presence of large fluorescence peaks or the Rh L lines. Diffraction amplitudes were then normalised to the incident intensity and modelled diffraction peaks drawn from a random normal sample of normalised diffraction amplitudes. These modelled peaks were distributed throughout the energy range $0.0 \text{ keV} \leq E \leq 15\text{keV}$ and then multiplied by the incident intensity, resulting in a distribution of diffraction peaks in units of counts/min.

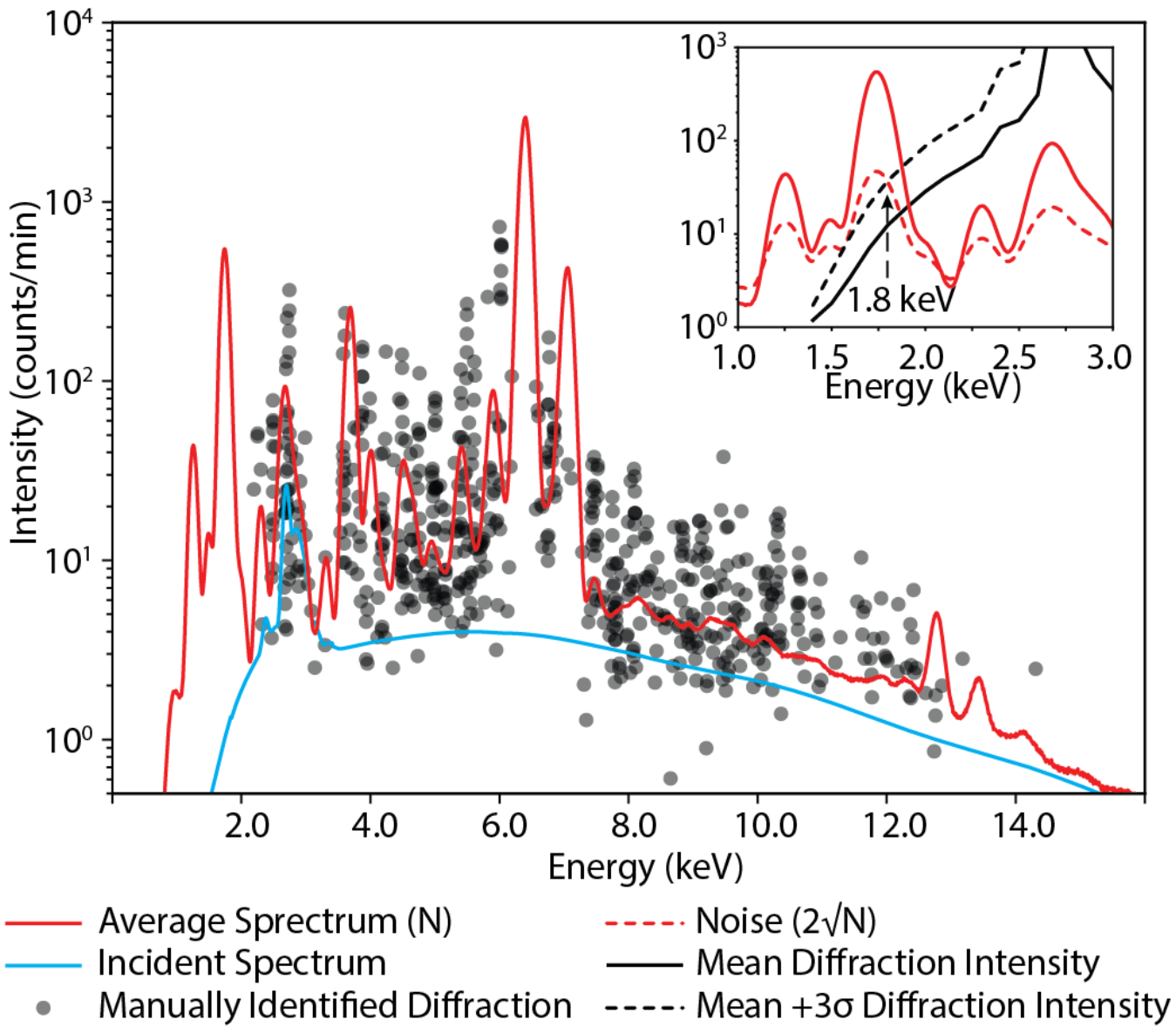

**Figure 9** Manually identified diffraction peak intensities from 100 random points (98 contained diffraction peaks; mean 6.5 peaks/point) drawn from the *Dourbes* PIXL scan, together with the sum XRF data and incident spectrum. The inset shows the simulated mean and mean plus three standard deviations of the simulated diffraction intensities (solid and dashed black lines, respectively) together with the average measured spectrum for the and the calculated noise threshold (solid and dashed red lines, respectively). The low incident intensity combined with the relatively strong Si K peak results in diffraction unlikely to be visible above the noise threshold at energies below ~ 1.8 keV.